\documentclass{article}

\usepackage[square,sort,comma,numbers]{natbib}
\usepackage{relsize}
\usepackage[svgnames,dvipsnames]{xcolor}
\usepackage{amssymb}
\usepackage[T1]{fontenc}
\usepackage{mathtools}
\usepackage{breqn}
\usepackage{braket}
\usepackage{physics}
\usepackage{tikz}
\usepackage{xparse}
\usepackage{floatrow}
\usepackage{varwidth}
\usepackage[inline]{enumitem}
\usepackage{bm}
\usepackage[unicode]{hyperref}
\usepackage[margin=1.25in,headheight=13.6pt]{geometry}
\usepackage{tasks}
\usepackage[utf8]{inputenc}

\usepackage{amsthm}

\usepackage[noabbrev,capitalize,nameinlink]{cleveref}
\usepackage{changepage}
\usepackage[normalem]{ulem}
\usepackage{booktabs}
\usepackage{array}
\usepackage{graphicx}
\usepackage{soul}
\usepackage[shortcuts]{extdash}
\usepackage{appendix}
\usepackage{pbox}
\usepackage{sectsty}
\usepackage{microtype}
\usepackage{flafter}

\hypersetup{%
  colorlinks,
  bookmarksnumbered,
  pdfencoding=unicode,
  allcolors=DarkSlateGrey
}

\newcolumntype{L}[1]{>{\raggedright\let\newline\\\arraybackslash\hspace{0pt}}m{#1}}
\newcolumntype{C}[1]{>{\centering\let\newline\\\arraybackslash\hspace{0pt}}m{#1}}
\newcolumntype{M}[1]{>{\centering\let\newline\\\arraybackslash\hspace{0pt}$}m{#1}<{$}}
\newcolumntype{R}[1]{>{\raggedleft\let\newline\\\arraybackslash\hspace{0pt}}m{#1}}

\usepackage{setspace}
\usepackage{eqparbox, etoolbox}
\newlist{rdescription}{description}{1}
\AtBeginEnvironment{rdescription}{%
\setlist[rdescription]{leftmargin =\dimexpr\eqboxwidth{Des}+\labelsep}}%

\SetLabelAlign{parright}{\strut\smash{\parbox[t]\labelwidth{\raggedleft#1}}}

\usetikzlibrary{automata, positioning, decorations.pathmorphing, calc, quotes} 

\tikzset{
    every state/.append style={
        execute at begin node=$,
        execute at end node=$
    },
    initial text = 
}

\usepackage{thmtools}
\usepackage{thm-restate}
\declaretheorem{theorem}
\declaretheorem[sibling=theorem]{lemma,corollary}

\theoremstyle{definition}
\newtheorem{fact}[theorem]{Fact}
\newtheorem{definition}[theorem]{Definition}

\crefname{fact}{fact}{facts}
\Crefname{fact}{Fact}{Facts}

\crefalias{constraint}{equation}
\crefname{constraint}{constraint}{constraints}
\Crefname{constraint}{Constraint}{Constraints}
\creflabelformat{constraint}{#2\textup{(#1)}#3} 
\crefalias{sentence}{equation}
\crefname{sentence}{sentence}{sentences}
\Crefname{sentence}{Sentence}{Sentences}
\creflabelformat{sentence}{#2\textup{(#1)}#3}
\crefalias{expression}{equation}
\crefname{expression}{expression}{expressions}
\Crefname{expression}{Expression}{Expressions}
\creflabelformat{expression}{#2\textup{(#1)}#3}

\NewDocumentEnvironment{delineate}{m}{\textcolor{cyan!70!black!}{> > > > Begin: #1 > > > >}}{\textcolor{red!70!black!}{< < < < End: #1 < < < <}}

\mathchardef\mhyphen="2D

\DeclarePairedDelimiter\paren\lparen\rparen

\makeatletter
\newcommand*{\IfItalicsTF}{%
  \ifx\f@shape\my@test@it
    \expandafter\@firstoftwo
  \else
    \expandafter\@secondoftwo
  \fi
}
\newcommand*{\my@test@it}{it}
\makeatother

\newcommand{\contextsensitivemathrm}[1]{\IfItalicsTF{\mathit{#1}}{\mathrm{#1}}}

\newcommand\machineformat[1]{\ensuremath{\contextsensitivemathrm{#1}}}
\newcommand\langclassformat[1]{\ensuremath{\mathsf{#1}}}

\newcommand{\langformat}[1]{\ensuremath{\mathtt{#1}}}

\NewDocumentCommand{\DTIME}{ o m }{\langclassformat{DTIME\IfValueTF{#1}{\paren[#1]{#2}}{\paren*{#2}}}}

\NewDocumentCommand{\defineautomata}{ m m }{%
    \expandafter\NewDocumentCommand\csname#1fa\endcsname{}{\ensuremath{\machineformat{#1fa}}}%
    \expandafter\NewDocumentCommand\csname rt#1fa\endcsname{}{\ensuremath{\machineformat{rt\mhyphen#1fa}}}%
    \expandafter\NewDocumentCommand\csname o#1fa\endcsname{ o }{\ensuremath{\machineformat{1#1fa\IfValueT{##1}{\paren*{##1}}}}}%
    \expandafter\NewDocumentCommand\csname t#1fa\endcsname{ o }{\ensuremath{\machineformat{2#1fa\IfValueT{##1}{\paren*{##1}}}}}%
    \expandafter\NewDocumentCommand\csname#1tm\endcsname{}{\ensuremath{\machineformat{#1tm}}}%
    \expandafter\NewDocumentCommand\csname #2FA\endcsname{ d<> }{\ensuremath{\langclassformat{#2FA}\IfValueT{##1}{\paren*{##1}}}}%
    \expandafter\NewDocumentCommand\csname RT#2FA\endcsname{ d<> }{\ensuremath{\langclassformat{RT\mhyphen#2FA}\IfValueT{##1}{\paren*{##1}}}}%
    \expandafter\NewDocumentCommand\csname O#2FA\endcsname{ o d<> }{\ensuremath{\langclassformat{1#2FA}\IfValueTF{##1}{\paren*{##1\IfValueT{##2}{, ##2}}}{\IfValueT{##2}{\paren*{##2}}}}}%
    \expandafter\NewDocumentCommand\csname T#2FA\endcsname{ o d<> }{\ensuremath{\langclassformat{2#2FA}\IfValueTF{##1}{\paren*{##1\IfValueT{##2}{, ##2}}}{\IfValueT{##2}{\paren*{##2}}}}}%
}

\defineautomata{d}{D}
\defineautomata{n}{N}
\defineautomata{a}{A}
\defineautomata{p}{P}
\defineautomata{q}{Q}
\defineautomata{qc}{QC}

\newcommand{\ith}[2][th]{\ensuremath{#2}\text{#1}}

\newcommand\setneg[1]{\ensuremath{\overline{#1}}}

\newcommand{\PL}{\langformat{PAD}}

\newcommand{\lend}{\ensuremath{\rhd}}
\newcommand{\rend}{\ensuremath{\lhd}}

\setlist{itemsep=0pt}

\newlist{observations}{enumerate}{1}
\setlist[observations]{
    label=\arabic{*}.,
    ref=\arabic{*}
}
\crefname{observationsi}{observation}{observations}
\Crefname{observationsi}{Observation}{Observations}

\newlist{differences}{enumerate}{1}
\setlist[differences]{
    label=\arabic{*}.,
    ref=\arabic{*}
}
\crefname{differencesi}{difference}{differences}
\Crefname{differencesi}{Difference}{Differences}

\newlist{strategies}{enumerate}{1}
\setlist[strategies]{
    label=Strategy \arabic{*}:,
    ref=\arabic{*},
    labelwidth=\widthof{Strategy 1:},
    leftmargin=\parindent+\labelwidth+\labelsep
}
\crefname{strategiesi}{strategy}{strategies}
\Crefname{strategiesi}{Strategy}{Strategies}

\newlist{turingenum}{enumerate}{1}
\setlist[turingenum]{
    noitemsep,
    labelsep=.5em,
    leftmargin=1em+\parindent,
    labelwidth=1em,
    label=(\Roman{*}),
    ref=\Roman{*}
}

\crefname{turingenumi}{Stg.}{Stgs.}
\Crefname{turingenumi}{Stage}{Stages}

\SetLabelAlign{Center}{\hss#1\hss}

\newcommand{\narrowfont}[3]{\scalebox{#1}[1.0]{#3}}
\newcommand{\turinglabelformat}[1]{\narrowfont{0.85}{-20}{\scriptsize#1}}
\newlength{\turinglabelgap}

\ExplSyntaxOn
\DeclareExpandableDocumentCommand{\IfNoValueOrEmptyTF}{mmm}
 {
  \IfNoValueTF{#1}{#2}
   {
    \tl_if_empty:nTF {#1} {#2} {#3}
   }
 }
\ExplSyntaxOff

\NewDocumentEnvironment{turing}{ O{} m m }
 {\IfNoValueOrEmptyTF{#1}{\setlength{\turinglabelgap}{0em}}{\setlength{\turinglabelgap}{0.5em}}\small\begin{enumerate}[labelsep=0pt,align=left,parsep=0pt,leftmargin=\widthof{\turinglabelformat{#1}}+\turinglabelgap, 
 listparindent=0pt] 
  \item[]\ignorespaces#3\\[0.5em]
  \begin{turingenum}[
    nosep,
    align=Center,
    labelwidth=\widthof{\turinglabelformat{#1}},
    labelsep=\turinglabelgap,
    leftmargin=0em 
  ]}
 {\unskip\end{turingenum}\end{enumerate}}

\usepackage{crossreftools}
\makeatletter
\newcommand{\optionaldesc}[3]{%
  \phantomsection
#1\protected@edef\@currentlabel{#1}\protected@edef\cref@currentlabel{%
    [#3][\arabic{#3}][\cref@result]%
    #1%
  }\label{#2}%
}
\makeatother

\NewDocumentCommand{\defineturingitem}{ m m }{%
    \expandafter\NewDocumentCommand\csname#1item\endcsname{ o o m }{\IfValueTF{##1}{\item[\turinglabelformat{\optionaldesc{##1}{\IfValueTF{##2}{##2}{stg:##1}}{turingenumi}}]\begin{adjustwidth}{#2}{0pt}\ignorespaces##3\end{adjustwidth}}{\item[]\begin{adjustwidth}{#2}{0pt}\ignorespaces##3\end{adjustwidth}}}%
}

\defineturingitem{t}{0em}
\defineturingitem{tt}{1em}
\defineturingitem{ttt}{2em}
\defineturingitem{tttt}{3em}
\defineturingitem{ttttt}{4em}

\makeatletter
\def\squiggly{\bgroup \markoverwith{\lower3.9\p@\hbox{\sixly \scalebox{1.2}[0.65]{\char58}}}\ULon}
\makeatother

\def\mysout{\leavevmode\bgroup\def\ULthickness{1pt}\ULdepth=-.4ex\ULset}

\newcommand{\stkout}[1]{\begingroup\ifmmode\text{\mysout{\ensuremath{#1}}}\else\mysout{#1}\fi\endgroup}

\newcommand{\utkanworry}[1]{\textcolor{red!45!black!90}{\ifmmode\smash[b]{\squiggly{#1}}\else\squiggly{#1}\fi}}

\renewcommand{\textvisiblespace}[1][.7em]{%
  \makebox[#1]{%
    \kern.07em
    \vrule height.5ex
    \hrulefill
    \vrule height.5ex
    \kern.07em
  }
}

\DeclareMathAlphabet{\mathsl}{\encodingdefault}{\familydefault}{m}{sl}
\SetMathAlphabet{\mathsl}{bold}{\encodingdefault}{\familydefault}{bx}{sl}

\usepackage{fancyhdr}
\author{A. C. Cem Say\\\href{mailto:say@bogazici.edu.tr}{\texttt{cem.say@khas.edu.tr}}}
\title{Polynomial-time quantum advantage in language recognition for all sublogarithmic space bounds}
\date{\small \itshape
  Department of Computer Engineering,
 Kadir Has University,
  \.{I}stanbul,
  T\"{u}rkiye
  }

\NewDocumentCommand{\padlang}{ e{_} m }{\ensuremath{\PL_{\IfValueT{#1}{#1}}\paren*{#2}}}

\NewDocumentCommand{\padpair}{ s m }{%
    \IfBooleanTF{#1}%
    {\ensuremath{\paren*{\padlang{#2}, \padlang{\setneg{#2}}}}}%
    {\ensuremath{\paren{\padlang{#2}, \padlang{\setneg{#2}}}}}%
}

\NewDocumentCommand{\branch}{ m o }{\makebox{\textsc{[#1]}\IfValueT{#2}{ Branch #2:}}}
\NewDocumentCommand{\branchpr}{ m o }{\branch{\,Probability: \ensuremath{#1}\,}[#2]}
\NewDocumentCommand{\branchperc}{ m o }{\branch{#1\% prob.}[#2]}

\NewDocumentCommand{\vartextvisiblespace}{ O{.7em} O{.7ex} }{%
  \makebox[#1]{%
    \kern.07em
    \vrule height#2
    \hrulefill
    \vrule height#2
    \kern.07em
  }
}

\newcommand{\blanksymb}{\ensuremath{\text{\vartextvisiblespace}}}
\NewDocumentCommand{\Qpub}{ e{_} }{\ensuremath{Q_{\textnormal{pub}\IfValueT{#1}{,#1}}}}
\NewDocumentCommand{\Qpri}{ e{_} }{\ensuremath{Q_{\textnormal{pri}\IfValueT{#1}{,#1}}}}
\NewDocumentCommand{\Qcom}{ e{_} }{\ensuremath{Q_{\textnormal{com}\IfValueT{#1}{,#1}}}}
\NewDocumentCommand{\bpub}{ e{_} }{\ensuremath{b_{\textnormal{pub}\IfValueT{#1}{,#1}}}}
\NewDocumentCommand{\bpri}{ e{_} }{\ensuremath{b_{\textnormal{pri}\IfValueT{#1}{,#1}}}}

\makeatletter

\def\@testdef #1#2#3{%
  \def\reserved@a{#3}\expandafter \ifx \csname #1@#2\endcsname
 \reserved@a  \else
\typeout{^^Jlabel #2 changed:^^J%
\meaning\reserved@a^^J%
\expandafter\meaning\csname #1@#2\endcsname^^J}%
\@tempswatrue \fi}

\begin{document}

\maketitle

\begin{abstract}
\noindent 
We prove  that quantum finite automata can recognize non-context-free languages on a unary alphabet with bounded error, resolving a question that has been open since 2013. 
For this purpose, we provide computable-amplitude, bounded-error, quadratic-time two-way finite automata with quantum and classical states (2QCFAs) for all members of a family $\mathcal{F}$ of languages introduced by Bertoni, Bianchi and D'Alessandro.
Emblematically, the set \textit{FIBONACCI} 
of all strings whose lengths are Fibonacci numbers is  a member of $\mathcal{F}$.
We then prove that no sublogarithmic-space probabilistic Turing machine can recognize \textit{FIBONACCI} with bounded error, even when unlimited runtime budgets and unrestricted transition probabilities are allowed. This lets us conclude that polynomial-time quantum computers are superior to their classical counterparts when operating under any common space bound 
  in $o(\log n)$, improving over previous work that settled the $o(\log \log n)$-space case.  
\vspace{10pt}

\noindent\textbf{Keywords:}  quantum finite automata, probabilistic Turing machines, quantum advantage, Fibonacci numbers
\end{abstract}

\section{Introduction}\label{sec:intro}

Which computational tasks are easy for quantum machines, but hard (or even impossible) for their classical counterparts? Although this question has been studied since the introduction of formal models of quantum computation in the late 20th century,  proofs of quantum superiority in language recognition problems are still rare. Defining \textit{quantum advantage} as a proper inclusion
\begin{equation}\label{eq:genqa}
    \mathsf{BPTISP}(t(n),s(n))\subsetneq \mathsf{BQTISP}(t(n),s(n))
\end{equation}
of  complexity classes of languages recognized with bounded error by probabilistic (resp. quantum) Turing machines running in expected time $t(n)$ within worst-case space $s(n)$ for inputs of length $n$, unconditional proofs of such  inclusions  have only been achieved  by restricting the common space bound $s(n)$ for the compared machines to  sublogarithmic functions, as we summarize below.

 The two-way finite automaton with quantum and classical states (2QCFA), a model of computation defined by Ambainis and Watrous \cite{AW02}, can be used in proofs of statements of the type  (\ref{eq:genqa}). A 2QCFA may be viewed as a classical two-way finite automaton (a Turing machine which is not allowed to move its work tape head) that has been augmented with a quantum register which can hold a small number of qubits. Ambainis and Watrous showed that these machines are superior to their classical probabilistic counterparts in the following ways.
\begin{itemize}
    \item  A 2QCFA can recognize the language $\mathit{EQ}=\Set{\mathtt{a}^n \mathtt{b}^n | n\geq 0}$ with bounded error in polynomial time. Since no probabilistic Turing machine (PTM) employing $o(\log \log n)$ work tape cells for inputs of length $n$ can recognize a nonregular language like $\mathit{EQ}$ in polynomial time \cite{DS90}, this constitutes a quantum advantage result in that small-space regime:   \begin{equation}\label{eq:awpoly}
        \mathsf{BPTISP}(n^{O(1)},o(\log \log n))\subsetneq \mathsf{BQTISP}(n^{O(1)},o(\log \log n)).
    \end{equation}
    \item A 2QCFA can recognize $\mathit{PAL}$, the language of palindromes on the alphabet $\{\mathtt{a},\mathtt{b}\}$, in exponential expected time, establishing 
    \begin{equation*}
        \mathsf{BPTISP}(2^{O(n)},o(\log n))\subsetneq \mathsf{BQTISP}(2^{O(n)},o(\log n)),
    \end{equation*}
    since previous work by Dwork and Stockmeyer showed that no sublogarithmic-space PTM can recognize $\mathit{PAL}$ regardless of its time budget \cite{DS92}.
    \end{itemize}

Since superpolynomial-time algorithms are considered to be prohibitively expensive, it is  interesting to ask whether a counterpart of the polynomial-time advantage expressed in  (\ref{eq:awpoly}) could be proven for larger common space bounds. Recently, we were able to show \cite{S26c} the existence of an infinite set 
$\mathcal{S}$ of functions in $(\log n)^{\omega(1)}\cap n^{o(1)}$ such that for every $f\in\mathcal{S}$,  a  quantum advantage statement of the form 
\begin{equation*}
\mathsf{BPTISP}(2^{O(f(n))},o(\log f(n)))\subsetneq \mathsf{BQTISP}(2^{O(f(n))},o(\log f(n))) 
\end{equation*}
is witnessed by a corresponding language  obtained by padding members of $\mathit{PAL}$ by an amount determined by $f$. However, although our 2QCFA construction in \cite{S26c} allows us to pick  successively slower-growing functions in $(\log n)^{\omega(1)}$ for the role of $f(n)$,  this approach does not yield a quantum advantage result where the quantum machine has polynomial runtime, since $2^{f(n)}$ is superpolynomial for all $f(n)\in (\log n)^{\omega(1)}$.

In this paper, we prove polynomial-time quantum advantage under all sublogarithmic   space bounds, i.e.,
\begin{equation}\label{eq:result}
      \mathsf{BPTISP}(n^{O(1)},o(\log n))\subsetneq \mathsf{BQTISP}(n^{O(1)},o(\log n)).
\end{equation}
The language we use to establish this inequality is
\[    \mathit{FIBONACCI}=\Set{\mathtt{a}^n \mid n\text{ is a Fibonacci number}},
\]
and our construction of a 2QCFA for this language also solves an open problem about the power of bounded-error quantum finite automata regarding languages on unary alphabets, as we describe below.

The superiority of quantum finite automata over their classical counterparts on unary inputs had previously been demonstrated only 
in state complexity and in the recognition of promise problems
\cite{AF98,GY18}.
For language recognition, however, it remained open whether 
 a nonregular unary language could be
recognized with bounded error by a two-way quantum finite automaton,
 even when
arbitrary, possibly uncomputable transition amplitudes were allowed
and no running-time bound was imposed
\cite{Yak13,BGRY16,SY17,KY21}.
We answer this question affirmatively for the 2QCFA model,
using computable transition amplitudes and polynomial expected time.
In fact, we exhibit a family  $\mathcal{F}$ 
of unary languages containing infinitely many nonregular languages, including \textit{FIBONACCI}, all of whose members can be recognized by 2QCFAs with two qubits in quadratic expected time and with just one qubit in cubic expected time.
We conclude the proof of Inequality (\ref{eq:result}) by showing that no bounded-error probabilistic Turing machine, even one with arbitrary real transition probabilities and no restrictions on its
running time, can recognize \textit{FIBONACCI} within sublogarithmic space.

The rest of this paper is structured as follows. Section \ref{sec:defs} presents the definitions of the models of computation that will feature in our proofs, and cites two important results on small-space nondeterministic and probabilistic computation which will be used in the proof of Theorem \ref{thm:fibonacci-classical-lower-bound} about the inability of PTMs to recognize \textit{FIBONACCI} within $o(\log n)$ space. In Section \ref{sec:family}, we define the language family $\mathcal{F}$, prove that it is infinite, and show that it includes \textit{FIBONACCI}. Section \ref{sec:2qcfas} presents two alternative methods which can be used to construct 2QCFAs recognizing any desired member of $\mathcal{F}$ with bounded error. Section \ref{sec:impos}  proves Theorem \ref{thm:fibonacci-classical-lower-bound} and derives Inequality (\ref{eq:result}). Section \ref{sec:conc} is a conclusion. 

\section{Definitions and background}\label{sec:defs}

We now define the classical and quantum models of computation upon which our claim of quantum advantage will rest. The common architecture is that of Turing machines, with a read-only input head and a classical work tape. Both tape heads can move bidirectionally. 
The input string is sandwiched between special endmarker symbols. The transition function is assumed to never attempt to move the input head  beyond the area delimited by the endmarkers, nor the work head  to the left of its initial position. The work tape is initially blank. The architectural additions associated with the quantum model will be described below.

In the following, $\Tilde{\mathbb{R}}$ denotes the set of polynomial-time computable real numbers, that is,  any real which can be computed by some deterministic algorithm to within any
desired $2^{-n}$ in time polynomial in $n$. Usage of this collection of numbers in the descriptions of the transition functions of both the classical and quantum machines will ensure a fair comparison of the power of the two models \cite{BV97,NO09}.

\begin{definition}\label{def:ptm}
A \emph{probabilistic Turing machine (PTM)}  is a 7\=/tuple  $\paren*{Q,\Sigma,K,\delta,q_0,q_{acc},q_{rej}}$, where
\begin{itemize}
    \item $Q$ is the finite set of states,
    \item $\Sigma$ is the finite input alphabet, not containing the left and right endmarkers $\lend$ and $\rend$, 
    \item $K$ is the finite work alphabet, including the blank symbol \blanksymb,
    \item 
    $\delta: \paren*{Q \setminus \Set{q_{acc},q_{rej}}} \times \paren*{\Sigma \cup \Set{\lend, \rend}} \times K  \times Q \times K \times \Set{-1,0,1}^2 \to \Tilde{\mathbb{R}}\cap [0,1]$  is the transition function, where for each fixed $q$, $\sigma$, and $\kappa$,  the sum of 
    $\delta(q,\sigma,\kappa,q',\kappa',d_i,d_w)$ over all $q'$, $\kappa'$, $d_i$ and $d_w$ equals one,
    \item $q_0 \in Q$ is the start state, and
    \item $q_{acc}, q_{rej} \in Q$, such that $q_{acc}\neq q_{rej}$, are the accept and reject states, respectively.
\end{itemize}
\end{definition}

 At the start of the computation of a  PTM $M$ on input $w \in \Sigma^*$,  the input head is located on the first symbol of   the string $\lend w \rend$, and the machine is in state $q_0$.  If $M$ is in some state $q  \notin \Set{q_{acc},q_{rej}}$ with the input head scanning some symbol $\sigma$ at the \ith{i} tape position and the work head scanning some symbol $\kappa$ at the \ith{j} tape position,
 it  switches to state $q'$, sets the scanned work symbol to $\kappa'$, and locates the input (resp. work) head at the \ith{(i+d_i)} (resp. \ith{(j+d_w)}) position, with probability     $\delta(q,\sigma,\kappa,q',\kappa',d_i,d_w)$.
If the machine is in state $q_{acc}$ (resp. $q_{rej}$), it halts and accepts (resp. rejects).

A PTM is said to \emph{run within space} $s(n)$ if, on any input of length $n$, at most $s(n)$ work tape cells are scanned throughout all probabilistic branches of the computation. 

If one disregards the numerical values of the transition probabilities of a PTM $M$, retaining only those transitions with positive probabilities, one obtains a \textit{nondeterministic Turing machine} with the same space usage as $M$. 

\begin{definition}\label{def:nondetsp}
    \cite{G90} A function $s(n)$ is said to be \textit{nondeterministically space constructible}  if there exists a nondeterministic Turing machine which runs within space $s(n)$ and uses exactly $s(n)$ work tape cells on at least one computation path on every input of length $n$.
\end{definition}

 The following theorem is due to Geffert \cite{G90}.

\begin{fact}\label{fact:geffert}
    \cite{G90} If \(s(n)\) is nondeterministically space constructible and \(s(n)=o(\log n)\), then there exists \(n_0\) such that, for every \(n\ge n_0\),
\[
s(n)=s(n+n!)=s(n+2n!)=s(n+3n!)=\cdots.
\]
\end{fact}

A \emph{two\-/way probabilistic finite automaton (2PFA)} is a PTM which never uses its work tape. Any  
computation performed by a PTM $M$ that runs within $O(1)$ space can also be performed by a 2PFA which encodes all possible work tape contents of $M$ in its state set. 

For $0\le\varepsilon<1/2$, a (probabilistic or quantum)
Turing machine $M$ is said to \textit{recognize} a language $L$
with error bound $\varepsilon$ if, for every input
string $w\in\Sigma^*$,
\begin{itemize}
    \item if $w\in L$, $M$ accepts $w$ with probability
    at least $1-\varepsilon$, and
    \item if $w\notin L$, $M$ accepts $w$ with probability
    at most $\varepsilon$.
\end{itemize}
If such an $\varepsilon$ exists, we say that $M$
recognizes $L$ with bounded error.

 $\mathsf{BPTISP}(t(n),s(n))$ denotes the class of languages recognizable with bounded error by PTMs running within space $s(n)$ and in expected time $t(n)$. When only the space complexity is considered, without regard to runtime, one uses class names of the form $\mathsf{BPSPACE}(s(n))$.

Our impossibility result regarding the capabilities of sublogarithmic-space PTMs in Section \ref{sec:impos} will be seen to hold even when the machine descriptions are allowed to contain arbitrary real numbers between 0 and 1 (i.e. from a much larger set than the one used in  Definition \ref{def:ptm}) as possible values of the transition function. The class of languages recognized with bounded error with $s(n)$-space PTMs with such unrestricted transition probabilities will be denoted by $\mathsf{BPSPACE}_{\mathbb{R}}(s(n))$.

The following important result about the weakness of bounded-error 2PFAs with unary input alphabets has been proven by Ka{\c{n}}eps \cite{Ka91}:

\begin{fact}\label{fact:kaneps}
\cite{Ka91}  $\mathsf{BPSPACE}_{\mathbb{R}}(O(1))$ contains no nonregular language on a unary alphabet.
\end{fact}

A  deterministic Turing machine is   simply a PTM whose transition function is restricted so that its range is the set $\Set{0,1}$. 
A quantum Turing machine  
 can  be modeled as a deterministic Turing machine augmented by adding  a second, quantum work tape, each cell of which holds a qubit, as well as a finite quantum register and a classical  measurement register of fixed size. As we will see, 
each computational step of $M$ begins with  a \textit{quantum transition}, which operates on a fixed number of qubits in the quantum part of the machine and stores the outcome of that operation in a measurement register, and concludes with a \textit{classical transition}, which updates the classical state, classical work tape, and the three head positions, based on the presently scanned input and classical work tape symbols, and the value in the measurement register. Let $\Tilde{\mathbb{C}}=\Set{x+y\sqrt{-1}\mid x,y\in \Tilde{\mathbb{R}}}$. The following description matches those in \cite{W03,R21,S26a} closely.

\begin{definition}\label{def:qtm}
A \emph{quantum Turing machine (QTM)}  is an 11-tuple  $\paren*{Q,\Sigma,K,T,k,\delta_Q,\delta_C,q_0,\tau_0,q_{acc},q_{rej}}$, where
\begin{itemize}
    \item $Q$ is the finite set of classical states,
    \item $\Sigma$ is the finite input alphabet, not containing  $\lend$ and $\rend$, 
    \item $K$ is the finite classical work alphabet, including the blank symbol \blanksymb,
    \item $T$ is the finite set of possible values of the measurement register,
    \item $k$, a positive integer, is the number of qubits in the quantum register,
    \item $\delta_Q: \paren*{Q \setminus \Set{q_{acc},q_{rej}}} \times \paren*{\Sigma \cup \Set{\lend, \rend}} \times K \to \Delta$, where $\Delta$ is the set of all selective quantum operations \cite{W03} that have operator-sum representations consisting of matrices of  numbers in $\Tilde{\mathbb{C}}$, is the quantum transition function, 
    \item $\delta_C: \paren*{Q \setminus \Set{q_{acc},q_{rej}}} \times \paren*{\Sigma \cup \Set{\lend, \rend}} \times K \times T  \times Q \times K \times \Set{-1,0,1}^3 \to \Set{0,1}$ is the classical transition function, where for each fixed $q$, $\sigma$,  $\kappa$ and $\tau$,  the sum of 
$\delta_C(q,\sigma,\kappa,\tau,q',\kappa',d_i,d_{cw},d_{qw})$ over all $q'$, $\kappa'$,  $d_i$, $d_{cw}$ and  $d_{qw}$ equals one, 
    \item $q_0 \in Q$ is the initial   state,
    \item $\tau_0 \in T$ is the initial value of the measurement register, and
    \item $q_{acc}, q_{rej}\in Q$, such that $q_{acc} \neq q_{rej}$, are the accept and reject states, respectively.
\end{itemize}
\end{definition}

At the start of  computation,  a QTM $M$ is in state $q_0$, the measurement register contains $\tau_0$, the input head  is located on the left endmarker $\lend$,  the classical work tape contains all blanks, and all qubits of the finite quantum register and the quantum work tape are in their $\ket{0}$ states.   If $M$ is in some non-halting state $q$, with the input head scanning the symbol $\sigma$ and the classical work tape head scanning the symbol $\kappa$, the selective quantum operation 
$\delta_Q(q,\sigma,\kappa)$
acts on the quantum register and the qubit presently scanned by the quantum work tape head. 
As a result of this action, 
those $k+1$ qubits evolve, and some output $\tau$ is stored in the measurement register with an associated probability. The following classical transition
updates the machine state to $q'$, changes the presently scanned classical work tape symbol to $\kappa'$, and moves the input, classical work and quantum work heads in the directions indicated by the increments $d_i$, $d_{cw}$, and $d_{qw}$, respectively, if and only if $\delta_C(q,\sigma,\kappa, \tau,q',\kappa',d_i,d_{cw},d_{qw})=1$.
$M$ halts with acceptance (resp. rejection) when it enters the  state $q_{acc}$ (resp. $q_{rej}$).

A QTM is said to \textit{run within space} $s(n)$ if, on any input of length $n$, at most $s(n)$ cells are scanned on both the classical and quantum work tapes during the computation. $\mathsf{BQTISP}(t(n),s(n))$ is the class of languages recognizable with bounded error by QTMs running in expected time $t(n)$ and within space $s(n)$.

Analogously to the relationship between PTMs and 2PFAs, a \textit{two-way finite automaton with quantum and classical states (2QCFA)} is a QTM which never uses its classical and quantum work tapes. We note that this definition \cite{R21} allows these machines to use a more flexible set of selective quantum operations in their quantum transition functions than stipulated by Ambainis and Watrous' original 2QCFA definition in \cite{AW02}, where only 
unitary transformations and orthogonal measurements were permitted. We will take care to specify the concrete 2QCFA algorithms in Section \ref{sec:2qcfas} so that their transitions conform to the more restricted Ambainis--Watrous definition, in order to show that the superiority over classical automata they demonstrate is not dependent on that detail. 

Since 2QCFAs are constant-space QTMs, the polynomial-time 2QCFAs to be presented in Section \ref{sec:2qcfas} will witness the inclusion of the languages they recognize with bounded error in the class $\mathsf{BQTISP}(n^{O(1)},O(1))$. In order to describe the qubit counts and time complexity of those machines with finer resolution, we define $\mathsf{B2QCFA}(k,t(n))$ as the class of languages $L$ for which there is a 2QCFA, with at most $k$ qubits in its quantum register, that recognizes $L$ with bounded error, and has
expected running time at most $t(n)$ on all inputs of length at most $n$.

\section{A family of languages}\label{sec:family}

Consider the unary alphabet $\Sigma=\Set{\mathtt{a}}$ and the function $f : \Sigma^* \rightarrow \mathbb{R}$ defined as
\[f(\mathtt{a}^n)=n^2\sin^2(\pi n \varphi),
\] where $\varphi=\frac{1+\sqrt{5}}{2}$.
Given a  real number $\lambda$, we define the following languages with \textit{cut-point $\lambda$}: 
\[
L_{f,>\lambda}= \Set{w\in \Sigma^*\mid f(w) >\lambda}
\]
\[
L_{f,<\lambda}= \Set{w\in \Sigma^*\mid f(w) <\lambda}
\]
The cut-point is said to be
\textit{isolated} if there exists a positive $\delta$ such that $|f(w) -\lambda|\ge\delta$, for any $w\in \Sigma^*$.

In their  study of the function $f$ and the languages associated with it, Bertoni, Bianchi, and D'Alessandro \cite{BBD12} proved the following result.

\begin{fact}\label{fact:f1} (Theorem 4.2 of \cite{BBD12}): 
For every rational $\rho>\frac{\pi^2}{5}$, there exists a rational $\lambda\ge\rho$ such that
\begin{itemize}
    \item $L_{f,>\rho}$ is not context-free, and
    \item $\lambda$ is isolated  and  $L_{f,>\lambda}=L_{f,>\rho}$.
\end{itemize}
\end{fact}

Let $\mathcal{F}$ be defined as the set $\Set{L \mid L\in\Set{L_{f,>\lambda},L_{f,<\lambda}}, \text{$\lambda\in\mathbb{R}$ and $\lambda$ is isolated}}$.

We now use well-known facts about the relationship between the Fibonacci sequence and the golden ratio $\varphi$ to show that $\mathcal{F}$ is an infinite set. Let $F_k$ denote the $k$th Fibonacci number, with
$F_0=0$ and $F_1=1$.

\begin{lemma}
The family $\mathcal F$ contains infinitely many pairwise
distinct non-context-free languages.
\end{lemma}

\begin{proof}
For every fixed positive integer $h$, we will consider the limit $\lim_{k\to\infty}f(\mathtt a^{hF_k})$. Using the equality 
\[F_k\varphi-F_{k+1}=(-1)^{k+1}\varphi^{-k},
\]
we write
\begin{equation}\label{eq:useful}
f(\mathtt a^{hF_k})
=
h^2F_k^2\sin^2(\pi h F_k \varphi)
=
h^2F_k^2\sin^2(\pi h\varphi^{-k}).
\end{equation}
As $k\rightarrow\infty$,  we have $\pi h\varphi^{-k}\rightarrow 0$, and
\[
\begin{aligned}
h^2F_k^2\sin^2(\pi h\varphi^{-k})
&\sim h^2F_k^2(\pi h\varphi^{-k})^2\\
&\longrightarrow\frac{\pi^2h^4}{5},
\end{aligned}
\]
where we use the fact
\[
\lim_{k\to\infty}\frac{F_k}{\varphi^k}
=\frac1{\sqrt5}
\]
in the last step.
Consequently, 
\[
\lim_{k\to\infty}f(\mathtt a^{hF_k})
=\frac{\pi^2h^4}{5}.
\]

For each $h\ge1$, choose a rational number $\rho_h$
such that
\[
\frac{\pi^2h^4}{5}
<\rho_h<
\frac{\pi^2(h+1)^4}{5}.
\]
By Fact~\ref{fact:f1}, there exists an isolated
cut-point $\lambda_h$ such that
$L_{f,>\lambda_h}=L_{f,>\rho_h}$, and  this language is non-context-free.
Thus $L_{f,>\lambda_h}\in\mathcal F$.

Since $\rho_h<\rho_{h+1}$, we have
$L_{f,>\lambda_{h+1}}\subseteq L_{f,>\lambda_h}$.
Moreover,
\[
\lim_{k\to\infty}f(\mathtt a^{(h+1)F_k})
=\frac{\pi^2(h+1)^4}{5}
\in(\rho_h,\rho_{h+1}).
\]
Hence, for all sufficiently large $k$,
\[
\mathtt a^{(h+1)F_k}
\in L_{f,>\lambda_h}
\setminus L_{f,>\lambda_{h+1}}.
\]
Therefore,
\[
L_{f,>\lambda_1}
\supsetneq L_{f,>\lambda_2}
\supsetneq L_{f,>\lambda_3}
\supsetneq\cdots,
\]
proving that $\mathcal F$ is infinite.
\end{proof}

In Section \ref{sec:2qcfas}, we show that all members of $\mathcal{F}$ can be recognized by bounded-error, polynomial-time 2QCFAs with computable amplitudes. We conclude this section by showing that the language 
\[
\mathit{FIBONACCI}
=\{\mathtt a^n \mid n\in\{F_k:k\ge0\}\}
\]
is a member of $\mathcal{F}$.

\begin{lemma}
$\mathit{FIBONACCI}
=L_{f,<5/2}$,
and $5/2$ is an isolated cut-point.
Consequently, $\mathit{FIBONACCI}\in\mathcal F$.
\end{lemma}

\begin{proof}
We first show that $n^2\sin^2(\pi n \varphi)$ is  less than the
cut-point 5/2 when $n=F_k$ for some $k$. The cases $k=0,1$ can be seen to satisfy this bound by inspection.
For all $k\ge2$, 
\begin{equation}\label{eq:fibgold}
 F_k<\varphi^k/2,   
\end{equation}
which can be proven by induction using the fact that
$\varphi^2=\varphi+1$.  Using Equation (\ref{eq:useful}),
the fact that $|\sin t|\le|t|$ for all $t$, and Inequality (\ref{eq:fibgold}), we obtain
\[
\begin{aligned}
f(\mathtt a^{F_k})
&=F_k^2\sin^2(\pi\varphi^{-k})\\
&\le\pi^2\left(\frac{F_k}{\varphi^k}\right)^2\\
&<\frac{\pi^2}{4}<\frac52.
\end{aligned}
\]

We now let $n$ be a non-Fibonacci positive integer, so $n\ge4$.
Let $m$ be the nearest integer to $n\varphi$, and set
\begin{equation}\label{eq:d}
d=m-n\varphi,     
\end{equation}
where $|d|\le1/2$.
Consider the integer
\[
D=m^2-mn-n^2.
\]
Note that $D\neq0$, since the only integer solution of \(m^2-mn-n^2=0\) is \((m,n)=(0,0)\), and we have \(m,n>0\).
By the classical Diophantine characterization of
Fibonacci numbers \cite{Matiyasevich08},
\[
|m^2-mn-n^2|=1
\]
only if $n$ is a Fibonacci number, so we have
$|D|\ge2$.

We note that
\[
\begin{aligned}
D
&=(n\varphi+d)^2-(n\varphi+d)n-n^2\\
&=n^2(\varphi^2-\varphi-1)+nd(2\varphi-1)+d^2.
\end{aligned}
\]
Using the identities
\[
\varphi^2-\varphi-1=0,
\qquad
2\varphi-1=\sqrt5,
\]
one obtains 
\[
D
=d(\sqrt5n+d).
\]

It follows that
\[
2\le |d|(\sqrt5n+|d|)
\le |d|(\sqrt5n+1/2),
\]
and therefore
\begin{equation}\label{eq:datleast}
   |d|\ge\frac{2}{\sqrt5n+1/2}. 
\end{equation}

Using Equation (\ref{eq:d}), the fact that $|\sin(\pi d)|\ge2|d|$ for
$|d|\le1/2$, and Inequality (\ref{eq:datleast}), we obtain
\[
\begin{aligned}
f(\mathtt a^n)
&=n^2\sin^2(\pi d)\\
&\ge4n^2d^2\\
&\ge\frac{16}{(\sqrt5+1/(2n))^2}\\
&\ge\frac{16}{(\sqrt5+1/8)^2}\\
&>\frac{25}{9}>\frac52.
\end{aligned}
\]

Hence
\[
f(\mathtt a^n)
\begin{cases}
<\pi^2/4,&n\text{ is Fibonacci},\\
>25/9,&n\text{ is not Fibonacci}.
\end{cases}
\]
Thus $L_{f,<5/2}=\mathit{FIBONACCI}$,
and $5/2$ is isolated, with isolation
constant
\[
\delta=
\min\left\{
\frac52-\frac{\pi^2}{4},
\frac{25}{9}-\frac52
\right\}>0.
\]
Consequently,
$\mathit{FIBONACCI}\in\mathcal F$.
\end{proof}

\section{2QCFAs for $\mathcal{F}$}\label{sec:2qcfas}

In this section, we furnish two proofs of the fact that all members of $\mathcal{F}$ can be recognized with bounded error by polynomial-time 2QCFAs. Subsection \ref{sec:quadratic} provides a template that can be used to build quadratic-time 2QCFAs with two qubits of quantum memory for any desired member of $\mathcal{F}$. Subsection \ref{sec:cubic} describes an alternative construction where each machine uses a single qubit and operates in cubic expected time.

\subsection{Quadratic-time machines}\label{sec:quadratic}

\begin{theorem}\label{thm:twoqubits}
    $\mathcal{F}\subseteq \mathsf{B2QCFA}(2,O(n^2))$.
\end{theorem}

\begin{proof}
 Figure \ref{fig:mquad} describes a  template that can be used to construct a 2QCFA $M_{<\lambda,\varepsilon}$ that recognizes the language $L_{f,<\lambda}$ with error bound $\varepsilon$, for any isolated cut-point $\lambda> 0$ and $\varepsilon\in(0,1/2)$.\footnote{If $\lambda<0$, the associated languages $L_{f,>\lambda}$ and $L_{f,<\lambda}$ are
$\Sigma^*$ and $\emptyset$, which are recognized by 
deterministic finite automata. The value $\lambda=0$ is not
isolated, since $f(\mathtt{a}^0)=0$.} By simply swapping the accept and reject states of the constructed machine, one obtains a 2QCFA that recognizes $L_{f,>\lambda}$ with the same error bound. The detailed description and analysis of $M_{<\lambda,\varepsilon}$ follow.  
    
\begin{figure}[htb!]
    \caption{The 2QCFA $M_{<\lambda,\varepsilon}$.  $w$ denotes the input string of length $n$.}
    \label{fig:mquad} 
    \begin{turing}[  (RW)]{V}{\textit{  }}
        \titem{If $n<N$, decide membership directly using a lookup table embedded in the classical control.}
        \titem{\{The counter $c$ is initialized to 0.\}}
        \titem[(E)]{Repeat the following experiment $K$ times:}
            \ttitem{Move the tape head to the first input symbol and set the first qubit to $\ket{0}$.}
            \ttitem[  (S)]{While the currently scanned symbol is  $\mathtt{a}$, do the following:}
                \tttitem{Perform rotation $R$ on the first qubit.}
                \tttitem{Move the tape head one square to the right.} 
            \ttitem[  (H)]{Move the tape head to the first input symbol.}
            \ttitem[  (RW)]{While the currently scanned symbol is not an endmarker, do the following:}
                \tttitem{Use the second qubit to simulate a fair coin flip. If the result is ``heads'', move right. Otherwise, move left.}
           \ttitem{If the random walk ended at the left endmarker, move the tape head one square to the right and goto Stage (S).}
            \ttitem{If the random walk ended at the right endmarker, do the following:}
                \tttitem[(M)]{Measure the first qubit and increase $c$ by 1 if you observe ${1}$.}
                \tttitem{Conclude this run of the experiment.}
        \titem[(F)]{\textit{Accept} if $c<T$; otherwise \textit{reject}.}

    \end{turing}
\end{figure}

In the pseudocode of Figure \ref{fig:mquad}, $N$, $K$ and $T$ are positive constants that depend on  $\lambda$ and $\varepsilon$, as will be explained shortly. The algorithm forms its accept/reject decision based on the statistics it collects from $K$ independent runs of the experiment performed in each iteration of the loop (E) in the figure.

Each run of the experiment starts with the first qubit  initialized to $\ket0$, and proceeds with  two alternating phases, called the \textit{sweep} (Stage (S)) and the \textit{halting test} that commences with Stage (H).

During each sweep, the first qubit is
subjected to the rotation
\[
R=
\begin{pmatrix}
\cos(\pi\varphi)&-\sin(\pi\varphi)\\
\sin(\pi\varphi)&\cos(\pi\varphi)
\end{pmatrix}
\]
once per input symbol as the head scans each $\mathtt{a}$ from  left to right.

After each sweep, the machine performs the halting test, which stops the experiment
with probability $q_n=1/(n+1)$, and leads to
 another sweep with the remaining probability. A biased coin with this   probability distribution
is implemented exactly by an unbiased random walk (RW)
on the input head positions $0,\ldots,n+1$,
starting at position $1$ and stopping upon reaching
either endmarker. By a standard result \cite{KS60} in the analysis of Markov chains, 
the probability that the walk terminates on the right endmarker is $\frac1{n+1}$. The experiment ends only if a random walk reaches the
right endmarker. 

Let $J$ denote the number of sweeps performed during a particular experiment.
Conditional on reaching any halting test, the probability
 of that test concluding the experiment is $q_n$, regardless of
the state of the first qubit. Consequently, $J$ is
geometrically distributed with parameter $q_n$. In other words, 
\[
\text{Pr}(J=j)=q_n(1-q_n)^{j-1}
\]
for all positive $j$.
Writing $\theta_n=\pi n\varphi$, the
first qubit is in state
\[
R^{nJ}\ket0
=\cos(J\theta_n)\ket0+\sin(J\theta_n)\ket1
\]
when the random walk terminates on the right endmarker. Measuring this qubit
in the computational basis at the end of the experiment produces outcome $1$
with probability
\[
\begin{aligned}
P_n
&=\sum_{j=1}^{\infty}
q_n(1-q_n)^{j-1}\sin^2(j\theta_n)\\
&=\frac{q_n}{2}\sum_{j=1}^{\infty}(1-q_n)^{j-1}
-\frac{q_n}{2}\sum_{j=1}^{\infty}(1-q_n)^{j-1}\cos(2j\theta_n)\\
&=\frac{q_n}{2}\sum_{j=1}^{\infty}(1-q_n)^{j-1}
-\frac{q_n}{2}\text{Re}\left(\sum_{j=1}^{\infty}(1-q_n)^{j-1}e^{2ij\theta_n}\right),\\
\end{aligned}
\]
where the last two equalities follow from the identities
\[
\sin^2t=(1-\cos2t)/2
\]
and
\[\cos t = \text{Re}(e^{it}).
\]
Summing the
geometric series and simplifying, we obtain
\begin{equation}\label{eq:pn}
\begin{aligned}
P_n
&=\frac{1}{2}-\frac{q_n}{2}\text{Re}\left(\frac{e^{2i\theta_n}}{1-(1-q_n)e^{2i\theta_n}}\right)\\
&=\frac{(2-q_n)\sin^2\theta_n}
{q_n^2+4(1-q_n)\sin^2\theta_n}\\
&=\frac{(2+3/n+1/n^2)f(\mathtt a^n)}
{1+4(1+1/n)f(\mathtt a^n)}
\end{aligned}
\end{equation}
for $n\ge 1$. We will  show that $\lambda$'s isolation induces a corresponding gap among the values of $P_n$ for all sufficiently large $n$. 

Define 
\[g(x)=\frac{2x}{1+4x}\] and consider the difference
\[
E_n(x)=\frac{(2+3/n+1/n^2)x}{1+4(1+1/n)x}-g(x).
\]
For every $x\ge0$ and $n\ge 1$, direct subtraction gives  
\begin{equation}\label{eq:lower}
E_n(x)=
\frac{
(3/n+1/n^2)x+(4/n+4/n^2)x^2
}{
(1+4x)\bigl(1+4(1+1/n)x\bigr)
}
\ge 0.
\end{equation}
Furthermore, since
\[
\frac{x}{(1+4x)^2}\le\frac1{16}\text{ and }\frac{x^2}{(1+4x)^2}\le\frac1{16}
\]
for all nonnegative $x$, we have
\begin{equation}\label{eq:upper}
\begin{aligned}
E_n(x)
&\le
\frac{(3/n+1/n^2)x+(4/n+4/n^2)x^2}
{(1+4x)^2}\\[2pt]
&\le
\frac1{16}\left(\frac3n+\frac1{n^2}\right)
+
\frac1{16}\left(\frac4n+\frac4{n^2}\right)\\[3pt]
&=\frac7{16n}+\frac5{16n^2}\le \frac7{16n}+\frac5{16n}=\frac{3}{4n}
\end{aligned}
\end{equation}
for all $x\ge0$ and $n\ge1$.

As a consequence of Equations (\ref{eq:pn}-\ref{eq:upper}), we have
\begin{equation}\label{eq:pnapprox}
0<P_n-g(f(\mathtt a^n))
\le\frac{3}{4n}
\end{equation}
for all $n\ge 1$.

Since $\lambda$ is isolated, there exists
$\delta\in(0,\lambda)$ such that, for every $n$,
\begin{equation}\label{eq:iso}
    f(\mathtt a^n)\le\lambda-\delta
\quad\text{or}\quad
f(\mathtt a^n)\ge\lambda+\delta.
\end{equation}
 Since $g$ is continuous, strictly increasing and bounded,
\[
g(\lambda-\delta)<g(\lambda+\delta)<1,
\]
and we pick a rational number $\tau$ and a real number $\eta\in(0,1)$ such that 
\begin{equation}\label{eq:sep}
    g(\lambda-\delta)<\tau-2\eta
<\tau+2\eta<g(\lambda+\delta).
\end{equation}

By Equation~(\ref{eq:pnapprox}), there is a
constant $N$ such that, for every $n\ge N$,
\[
P_n-g(f(\mathtt a^n))<\eta.
\]
Equations (\ref{eq:iso}) and (\ref{eq:sep}) then dictate that
\begin{equation}\label{eq:cases}
\begin{cases}
P_n<\tau-\eta,
  & f(\mathtt a^n)<\lambda,\\
P_n>\tau+\eta,
  & f(\mathtt a^n)>\lambda
\end{cases}
\end{equation}
for all $n\ge N$.

We plug this value $N$ as the constant of that name in the description of $M_{<\lambda,\varepsilon}$. The remaining constants in Figure \ref{fig:mquad}, namely, $K$ and $T$, will depend on the desired error bound $\varepsilon$.

Let $V/W$ be the reduced fraction equaling the rational $\tau$. We will ensure that $T=BV$ and $K=BW$, so that $T/K=\tau$,  for some positive integer $B$ which will be determined as explained below.

The experiment performed in each iteration of the main loop (E) of the pseudocode in Figure \ref{fig:mquad} has been shown above to be associated with a binary random variable with 
\[
\text{Pr}({1}\text{ is observed in Stage (M)})=P_n
\]
and 
\[
\text{Pr}({0}\text{ is observed in Stage (M)})=1-P_n.
\]
In Stage (F), the counter $c$ contains the number of experiments which concluded with ${1}$ being observed in Stage (M), and the machine accepts the input if and only if  the sum ($c$) of the $K$ independent (identically distributed) random variables in question is less than $T$, or, equivalently, if the proportion  of experiments ending with a 1 being observed ($c/K$) is less than $T/K=\tau$.

We therefore have that, if $f(\mathtt a^n)<\lambda$, $M_{<\lambda,\varepsilon}$ incorrectly rejects the input only if $c/K\ge \tau$. 
If $f(\mathtt a^n)>\lambda$, $M_{<\lambda,\varepsilon}$ incorrectly accepts the input only if $c/K< \tau$. 

A celebrated result from probability theory, named 
 Hoeffding's inequality \cite{BHK20},  bounds the probability that the sum of bounded independent random variables deviates from its expected value by more than a certain amount. Using Hoeffding's bounds and the inequalities in (\ref{eq:cases}), we obtain
 \[
\begin{cases}
\text{Pr}(c/K\ge \tau)\le e^{-2K\eta^2},
  & f(\mathtt a^n)<\lambda,\\
\text{Pr}(c/K< \tau)\le e^{-2K\eta^2}
  & f(\mathtt a^n)>\lambda
\end{cases}
\]
for all $n\ge N$.

 It is therefore sufficient to set the common factor $B$ of $T$ and $K$ to the smallest positive integer that makes $K$ large enough so that
 \[
 e^{-2K\eta^2}\le \varepsilon
 \]
 for the desired error bound $\varepsilon$.

We analyze the runtime. Each halting test
consists of a random walk with expected duration in $O(n)$ \cite{KS60}. Thus each ``round'' of each experiment, consisting of a sweep,
head repositioning, and a halting test, takes $O(n)$
expected time.

The probability that the $j$th round is reached is
$(1-q_n)^{j-1}$, and, conditional on reaching it, its
expected cost remains $O(n)$, uniformly in $j$.
Consequently, including initialization and the final
measurement, one experiment has expected running time
\[
O(n)+\sum_{j=1}^{\infty}(1-q_n)^{j-1}O(n)
=O(n/q_n)
=O(n^2).
\]
Since $K$ is fixed, the complete machine also runs in
$O(n^2)$ expected time.

Finally, all quantum transformations used above
have polynomial-time computable amplitudes: The entries of $R$
are in $\Tilde{\mathbb{R}}$, and the classical coin flips simulated in the random walks are also implementable with transitions with such amplitudes \cite[Corollary~7.3.16 and Theorem~7.3.18]{W00}. The construction uses
only two qubits. Therefore
\[
\mathcal F\subseteq
\mathsf{B2QCFA}(2,O(n^2)).
\]
\end{proof}

\subsection{Single-qubit machines}\label{sec:cubic}

\begin{theorem}
    $\mathcal{F}\subseteq \mathsf{B2QCFA}(1,O(n^3))$.
\end{theorem}

\begin{proof}
For an isolated cut-point $\lambda>0$ and an error bound
$\varepsilon\in(0,1/2)$, we construct a single-qubit
2QCFA $M^{(1)}_{<\lambda,\varepsilon}$ recognizing
$L_{f,<\lambda}$. Since $\lambda$ is isolated, swapping
the accepting and rejecting states gives a machine for
$L_{f,>\lambda}$. 

Figure~\ref{fig:mcubic} describes the machine. $M^{(1)}_{<\lambda,\varepsilon}$ performs an experiment (which is subtly different from the one described in the proof of Theorem \ref{thm:twoqubits}) a constant number of times.
The subroutine $\mathcal W$, defined below, performs a
random walk and reports either success or failure.
The positive integers $K$ and $T$ depend only on
$\lambda$ and $\varepsilon$.

\begin{figure}[htb!]
    \caption{The single-qubit 2QCFA
    $M^{(1)}_{<\lambda,\varepsilon}$.
    The subroutine $\mathcal W$ is defined in the proof.}
    \label{fig:mcubic}
    \begin{turing}[(R c)]{V}{\textit{  }}
        \titem{\textit{Accept} if the input is empty.}
        \titem{\{The counter $c$ is initialized to $0$.\}}
        \titem[(E)]{Repeat the following experiment
        $K$ times:}
            \ttitem[(A)]{Move the tape head to the first
            input symbol.}
            \ttitem{Use the qubit to simulate a fair coin
            flip. If the result is ``tails'', goto
            Stage~(W).}
            \ttitem{Set the qubit to $\ket{0}$.}
            \ttitem[(S)]{While the currently scanned
            symbol is $\mathtt a$, do the following:}
                \tttitem{Perform $R$ on the qubit.}
                \tttitem{Move the tape head one square
                to the right.}
            \ttitem[(PR)]{Measure the qubit in the
            computational basis.}
            \ttitem{If the outcome is $1$, increase $c$
            by $1$ and conclude this experiment.
            Otherwise, goto Stage~(A).}
            \ttitem[(W)]{Run $\mathcal W$. If it reports
            failure, goto Stage~(A).}
            \ttitem{Run $\mathcal W$ again. If it reports
            failure, goto Stage~(A).}
            \ttitem{Conclude this experiment.}
        \titem[(F)]{\textit{Accept} if $c<T$;
        otherwise, \textit{reject}.}
    \end{turing}
\end{figure}

We call each execution beginning at Stage~(A) a
\emph{round}. An experiment repeats rounds until either
the post-rotation test at Stage (PR) or the pair of random walks at Stage (W) concludes
it. Its Boolean outcome is defined to be $1$ if the
counter is incremented, and $0$ otherwise.


The rotation repeated during the sweep in Stage~(S) is
\[
R=
\begin{pmatrix}
\cos(\pi\varphi)&-\sin(\pi\varphi)\\
\sin(\pi\varphi)& \cos(\pi\varphi)
\end{pmatrix},
\]
as in the proof of Theorem \ref{thm:twoqubits}. Consequently, on an input of length $n\ge1$, the
measurement at Stage (PR) produces outcome $1$
with probability
\[
p_n=\sin^2(\pi n\varphi).
\]

The subroutine $\mathcal W$ first moves the head to the
first input symbol. It then performs a symmetric random
walk on positions $0,\ldots,n$, where position $0$ is the
left endmarker and position $n$ is the last input symbol.\footnote{Note the difference with the random walk described in Figure \ref{fig:mquad}, whose right boundary is the right endmarker.}
It reports failure upon reaching position $0$, and
success upon reaching position $n$.

Before taking a random-walk step from an input symbol,
the machine checks whether that symbol is the last one:
It moves the head right one square, checks whether the right
endmarker is scanned, and returns left one square.
If the current symbol is not the last one, a fair coin
flip determines whether the next random-walk step is
to the left or to the right. These boundary checks
require only a constant number of additional head
moves and classical states. When $n=1$, the initial
position is already the successful absorbing boundary.

Using standard facts about random walks \cite{KS60},
we conclude that $\mathcal W$ succeeds with probability $1/n$,
and its walk has expected length $n-1$.
Including head repositioning, coin flips, and boundary
checks, one call to $\mathcal W$ takes $O(n)$ expected
time.

In each round, the probability of concluding the
experiment with outcome $1$ is
\[
a_n=\frac{p_n}{2},
\]
whereas the probability of concluding it with outcome
$0$ is
\begin{equation}\label{eq:rw}
    b_n=\frac{1}{2n^2}.
\end{equation}
Equation (\ref{eq:rw}) follows because the random-walk
branch is selected with probability $1/2$, the first walk succeeds with probability $1/n$, and conditional on this success, the second walk also succeeds with probability  $1/n$.
All other outcomes restart the round.

Since $a_n+b_n>0$, each experiment concludes almost
surely. Its probability of producing outcome $1$ is
\[
\begin{aligned}
Q_n
&=\sum_{j=1}^{\infty}
  (1-a_n-b_n)^{j-1}a_n\\
&=\frac{a_n}{a_n+b_n}\\
&=\frac{n^2p_n}{1+n^2p_n}\\
&=\frac{f(\mathtt a^n)}{1+f(\mathtt a^n)}
\end{aligned}
\]
 for every $n\ge1$.

Define
\[
h(x)=\frac{x}{1+x}.
\]
Since $\lambda$ is isolated, there exists
$\delta\in(0,\lambda)$ such that, for every $n$,
\[
f(\mathtt a^n)\le\lambda-\delta
\quad\text{or}\quad
f(\mathtt a^n)\ge\lambda+\delta.
\]
The function $h$ is strictly increasing on
$[0,\infty)$. We can therefore choose a rational number
$\tau$ and a positive real number $\eta$ such that
\[
h(\lambda-\delta)<\tau-\eta
<\tau+\eta<h(\lambda+\delta).
\]
It follows that, for every nonempty input,
\[
\begin{cases}
Q_n<\tau-\eta,
    &f(\mathtt a^n)<\lambda,\\
Q_n>\tau+\eta,
    &f(\mathtt a^n)>\lambda.
\end{cases}
\]

Write $\tau=V/W$, where $V$ and $W$ are positive
integers with $V<W$, and set
\[
B=\left\lceil
\frac{\ln(1/\varepsilon)}{2W\eta^2}
\right\rceil,
\qquad K=BW,\qquad T=BV.
\]
The counter $c$ is the sum of the independent Boolean
outcomes of the $K$ experiments, each with mean $Q_n$.
Since $T/K=\tau$, Hoeffding's inequality gives
\[
\begin{cases}
\Pr(c\ge T)\le e^{-2K\eta^2}\le\varepsilon,
    &f(\mathtt a^n)<\lambda,\\
\Pr(c<T)\le e^{-2K\eta^2}\le\varepsilon,
    &f(\mathtt a^n)>\lambda.
\end{cases}
\]
Thus the machine recognizes $L_{f,<\lambda}$ with
error at most $\varepsilon$ on every nonempty input.
The empty input is accepted correctly because
$f(\mathtt a^0)=0<\lambda$.

We analyze the runtime. Each round takes $O(n)$
expected time and concludes the experiment with
probability
\[
r_n=a_n+b_n\ge\frac1{2n^2}.
\]
The probability that the $j$th round is reached is
$(1-r_n)^{j-1}$. Conditional on reaching it, its
expected cost remains $O(n)$, uniformly in $j$:
Head repositioning takes $O(n)$ time, and the tests
begin afresh with the same probabilities and expected
costs. Therefore one experiment has expected
running time
\[
\sum_{j=1}^{\infty}(1-r_n)^{j-1}O(n)
=O\!\left(\frac{n}{r_n}\right)
=O(n^3).
\]
Since $K$ is fixed, the complete machine also runs
in $O(n^3)$ expected time.

Only one qubit is used. 
The quantum operations consist only of
$R$, Hadamards for tossing the coin, bit-flip transformations for ``resetting'' the qubit if necessary, identity
operations, and computational-basis projective
measurements. They are all permitted in the
Ambainis--Watrous model and have polynomial-time computable amplitudes.
The experiment index and the counter $c$ are bounded
by the constant $K$, so they can be stored in the finite
classical control. This proves the theorem.
\end{proof}

\section{\textit{FIBONACCI} is impossible for sublogarithmic-space PTMs}\label{sec:impos}

We will use the following well-known property of the Fibonacci sequence \cite{R13}.

\begin{fact}\label{fact:pisano}
For every integer $q>1$, there exists a positive integer
$t$ such that
\[
F_{j+rt}\equiv F_j\pmod q
\]
for all nonnegative integers $j$ and $r$.
\end{fact}

\begin{theorem}\label{thm:fibonacci-classical-lower-bound}
No probabilistic Turing machine  recognizes $\mathit{FIBONACCI}$ with bounded error
using $o(\log n)$ work space on every computation path.
This holds even with arbitrary real transition probabilities
and without any restriction on running time. Thus, 
\[
\mathit{FIBONACCI}
\notin \mathsf{BPSPACE}_{\mathbb R}(o(\log n)).
\]
\end{theorem}

\begin{proof}
Suppose, to the contrary, that such a machine $M$ exists.
Let $s_M(n)$ be the maximum number of work-tape cells visited
on any computation path of $M$ on $\mathtt a^n$.
By assumption, $s_M(n)=o(\log n)$.

Let $N$ be the nondeterministic Turing machine obtained by retaining
exactly the positive-probability transitions of $M$.
$N$ witnesses that $s_M$ is nondeterministically
space constructible in the sense of Definition \ref{def:nondetsp}: Every computation path uses at
most $s_M(n)$ cells, and some path attains this maximum.
By Fact \ref{fact:geffert}, there exists $n_0$ such that
\begin{equation}\label{eq:constant-space-progression}
s_M(m+\ell m!)=s_M(m)
\end{equation}
for every $m\ge n_0$ and every integer $\ell\ge0$.



Choose a sufficiently large Fibonacci number $m=F_j$, and let
$q=m!$ and $c=s_M(m)$. By
Equation~\eqref{eq:constant-space-progression}, $M$ uses at most
the fixed number $c$ of work-tape cells on every input in
\[
R=\{\mathtt a^{m+\ell q}:\ell\ge0\}.
\]

Consider a 2PFA named $A$ which starts by checking the membership of its input in the regular language $R$, rejecting inputs outside $R$,
and then simulating $M$ on the remaining inputs. The bounded
work tape contents and work-head position of $M$ are stored in $A$'s
finite control, and the simulation preserves the transition
probabilities exactly. Therefore,
\[
K=R\cap\mathit{FIBONACCI}
\]
is recognized with bounded error by a 2PFA.
By Fact \ref{fact:kaneps}, every such unary language
is regular, even if $M$ (and therefore $A$) use arbitrary real transition probabilities
and unrestricted running time. Therefore, $K$ is regular.

 Note that $K$ contains all sufficiently long strings whose lengths are Fibonacci numbers that are congruent modulo $q$ to $F_j$. By Fact \ref{fact:pisano}, there exist infinitely many Fibonacci numbers with that property, so $K$ is infinite.

Since $\mathit{K}$ is an infinite regular unary language, it is ultimately periodic \cite{DDQ78}, and hence it has a
subset
\[
S=\{\mathtt a^{u+vp}:v\ge0\}
\]
for some integers $u\ge0$ and $p\ge1$. 

Choose a member $a^{F_k}$ of $S$ that is sufficiently long that 
\[
F_{k-1}>p.
\]
By its definition, $S$ must contain the string $a^{F_k+p}$. Like the lengths of all members of $S$, $F_k+p$ must be a Fibonacci number. But this is impossible, since  the smallest Fibonacci number greater than $F_k$ is
\[
F_{k+1}=F_{k}+F_{k-1}>F_k+p,
\]
which is a contradiction.
\end{proof}

\begin{corollary}\label{cor:main}
         $\mathsf{BPTISP}(n^{O(1)},o(\log n))\subsetneq \mathsf{BQTISP}(n^{O(1)},o(\log n))$.
\end{corollary}
\begin{proof}
    The subset relationship is immediate from the fact that a QTM with polynomial-time computable amplitudes  can simulate a PTM with transition probabilities in $\Tilde{\mathbb{R}}$ without using its quantum work tape and with no asymptotic overhead in time or space usage.\footnote{A transition with possible outcomes having
probabilities $p_1,\ldots,p_r$ can be simulated by a
selective quantum operation described by matrices containing the numbers $\sqrt{p_i}$ among their entries,
followed by the corresponding classical transition.
Such numbers are polynomial-time
computable by \cite{W00}.} Theorems \ref{thm:twoqubits} and \ref{thm:fibonacci-classical-lower-bound} prove the inequality. In fact, the \textit{FIBONACCI} language witnesses the strict inclusion
\[
\mathsf{BPTISP}(O(n^2),O(s(n)))
\subsetneq
\mathsf{BQTISP}(O(n^2),O(s(n)))
\]
for every function $s(n)\ge 1$ satisfying
$s(n)=o(\log n)$.
\end{proof}

\section{Conclusion}\label{sec:conc}

It is possible to define two-way quantum finite automata where the position of the input head is also ``quantum'', i.e., where the machine can be in a quantum superposition of configurations with different head positions. Such a model, introduced by Kondacs and Watrous \cite{KW97}, predates the 2QCFA, and is sometimes referred to as the 2KWQFA \cite{AY21}.  Although they are known to be able to recognize some nonregular languages like  $\mathit{EQ}$, many important questions about the capabilities of 2KWQFAs are open, and we do not know if they can recognize any nonregular languages on a unary alphabet with bounded error.

Although the single \textit{FIBONACCI} example (Theorem \ref{thm:fibonacci-classical-lower-bound}) is sufficient to establish the quantum advantage result of Corollary \ref{cor:main}, it should be possible to strengthen the arguments in the proof of Theorem \ref{thm:fibonacci-classical-lower-bound} to show that no nonregular member of $\mathcal{F}$ is in  $\mathsf{BPSPACE}_{\mathbb R}(o(\log n))$. Another possible avenue for further research is a deeper analysis of the minimum space requirements for the classical recognition of \textit{FIBONACCI}: Although a simple  deterministic logarithmic-space algorithm (which computes the elements of the Fibonacci sequence in order and compares each with the input length) is known to exist, it would for instance be interesting to rule out the existence of any classical algorithm that spends sublogarithmic space on input strings that are members of   \textit{FIBONACCI}.

\section*{Author contributions and use of artificial intelligence}

The author formulated the research questions, directed the
research, and prepared the manuscript. OpenAI's ChatGPT was
used extensively as a research assistant throughout this
work. Its contributions included suggesting algorithmic
ideas and proof strategies, assisting in the development
and analysis of the quantum automata presented in
Section \ref{sec:2qcfas} and the classical lower bound in Section \ref{sec:impos},
locating relevant literature, performing mathematical
derivations, and drafting and reviewing portions of the
manuscript. The AI-assisted scientific review tool Refine
was also used to obtain feedback on an earlier version
of the manuscript. The author has reviewed and verified
the mathematical arguments and takes full responsibility
for the originality, correctness, and presentation of
the results.

\section*{Acknowledgments}

The author thanks Utkan Gezer for the preparation of the \LaTeX{} infrastructure used in the figures, and Ben Golub for giving him access to  Refine. 

\bibliographystyle{abbrvnat}

\bibliography{references} 

@preamble{ " \newcommand{\noop}[1]{} " }

@misc{S26c,
      title={Subexponential-time quantum advantage beyond double-logarithmic Space}, 
      author={A. C. Cem Say},
      year={2026},
      eprint={2601.16695},
      archivePrefix={arXiv},
      primaryClass={cs.CC},
      url={https://arxiv.org/abs/2601.16695}, 
}

@misc{Yak13,
      title={Log-space counter is useful for unary languages by help of a constant-size quantum register}, 
      author={Abuzer Yakary{\i}lmaz},
      year={2013},
      eprint={1309.4767},
      archivePrefix={arXiv},
      primaryClass={cs.CC},
      url={https://arxiv.org/abs/1309.4767}, 
}

@book{DDQ78,
title = {Machines, Languages, and Computation},
author = {Peter J. Denning and Jack B. Dennis and Joseph E. Qualitz},
publisher= {Pearson College Div},
year = {1978}
}

@article{R13,
  author  = {Marc Renault},
  title   = {The Period, Rank, and Order of the
             {$(a,b)$-Fibonacci} Sequence Mod {$m$}},
  journal = {Mathematics Magazine},
  volume  = {86},
  number  = {5},
  pages   = {372--380},
  year    = {2013},
  doi     = {10.4169/math.mag.86.5.372}
}

@InProceedings{Ka91,
author="Ka{\c{n}}eps, J{\={a}}nis",
editor="Budach, L.",
title="Regularity of one-letter languages acceptable by 2-way finite probabilistic automata",
booktitle="Fundamentals of Computation Theory",
year="1991",
publisher="Springer Berlin Heidelberg",
address="Berlin, Heidelberg",
pages="287--296",
isbn="978-3-540-38391-8"
}

@inproceedings{AF98,
 author               = {Andris Ambainis and R\={u}si\c{n}\v{s} Freivalds},
 booktitle            = {FOCS'98: Proceedings of the 39th Annual Symposium on Foundations of Computer Science},
 pages                = {332--341},
 title                = {1-way quantum finite automata: strengths, weaknesses and generalizations},
 year                 = {1998},
 note = {(http://arxiv.org/abs/quant-ph/9802062)},
 }

@book{BHK20,
  author    = {Avrim Blum and John Hopcroft and Ravindran Kannan},
  title     = {Foundations of Data Science},
  publisher = {Cambridge University Press},
  year      = {2020},
  doi       = {10.1017/9781108755528},
  isbn      = {9781108485067}
}

@article{Matiyasevich08,
  author  = {Yuri V. Matiyasevich},
  title   = {Matiyasevich theorem},
  journal = {Scholarpedia},
  volume  = {3},
  number  = {7},
  pages   = {7095},
  year    = {2008},
  doi     = {10.4249/scholarpedia.7095}
}

@article{BBD12,
  author  = {Alberto Bertoni and Maria Paola Bianchi and Flavio D’Alessandro},
  title   = {Regularity of languages defined by formal series with isolated cut point},
  journal = {RAIRO. Theoretical Informatics and Applications},
  volume  = {46},
  pages   = {479--493},
  year    = {2012},
  doi     = {10.1051/ita/2012019}
}

@article{S26a,
    author = {Say, A. C. Cem},
    title = {Time hierarchies for sublogarithmic-space quantum computation},
    journal = {Theoretical Computer Science},
    pages = {115639},
    volume = {1061},
year={2026},
doi={10.1016/j.tcs.2025.115639}
}

@article{SY17,
    author = {Say, A. C. Cem and Yakary{\i}lmaz, Abuzer},
    title = {Magic coins are useful for small-space quantum machines},
    year = {2017},
    publisher = {Rinton Press, Incorporated},
    address = {Paramus, NJ},
    volume = {17},
    number = {11--12},
    xissn = {1533-7146},
    journal = {Quantum Information \& Computation},
    pages = {1027--1043},
    numpages = {17}
}

@InProceedings{R21,
  author =	{Remscrim, Zachary},
  title =	{{Lower bounds on the running time of two-way quantum finite automata and sublogarithmic-space quantum Turing machines}},
  booktitle =	{12th Innovations in Theoretical Computer Science Conference (ITCS 2021)},
  pages =	{39:1--39:20},
  series =	{Leibniz International Proceedings in Informatics (LIPIcs)},
  xISBN =	{978-3-95977-177-1},
  xISSN =	{1868-8969},
  year =	{2021},
  volume =	{185},
  editor =	{Lee, James R.},
  publisher =	{Schloss Dagstuhl -- Leibniz-Zentrum f{\"u}r Informatik},
  address =	{Dagstuhl, Germany},
  xURL =		{https://drops.dagstuhl.de/entities/document/10.4230/LIPIcs.ITCS.2021.39},
  xURN =		{urn:nbn:de:0030-drops-135781},
  xdoi =		{10.4230/LIPIcs.ITCS.2021.39},
  note={(Full version: \url{https://arxiv.org/abs/2003.09877})}
}

@incollection{AY21,
    author       = {Andris Ambainis and
                  Abuzer Yakary{\i}lmaz},
    editor       = {Jean{-}{\'{E}}ric Pin},
    title        = {Automata and quantum computing},
    booktitle    = {Handbook of Automata Theory},
    pages        = {1457--1493},
    publisher    = {European Mathematical Society Publishing House, Z{\"{u}}rich,
                  Switzerland},
    year         = {2021},
    xurl          = {https://doi.org/10.4171/Automata-2/17},
    xdoi          = {10.4171/AUTOMATA-2/17},
    xtimestamp    = {Mon, 11 Apr 2022 14:16:57 +0200},
    xbiburl       = {https://dblp.org/rec/books/ems/21/AmbainisY21.bib},
    xbibsource    = {dblp computer science bibliography, https://dblp.org}
}

@article{AW02,
    title = {Two-way finite automata with quantum and classical states},
    journal = {Theoretical Computer Science},
    volume = {287},
    number = {1},
    pages = {299--311},
    year = {2002},
    xnote = {Natural Computing},
    xissn = {0304-3975},
    xdoi = {https://doi.org/10.1016/S0304-3975(02)00138-X},
    xurl = {https://www.sciencedirect.com/science/article/pii/S030439750200138X},
    author = {Andris Ambainis and John Watrous}
}

@article{W03,
    author = {Watrous, John},
    title = {On the complexity of simulating space-bounded quantum computations},
    journal = {Computational Complexity},
    volume = {12},
    pages = {48--84},
    year = {2003}
}

@article{DS90,
    author = {Dwork, Cynthia and Stockmeyer, Larry},
    title = {A Time Complexity Gap for Two-Way Probabilistic Finite-State Automata},
    journal = {SIAM Journal on Computing},
    volume = {19},
    number = {6},
    pages = {1011--1023},
    year = {1990},
    xdoi = {10.1137/0219069},
    xURL = {https://doi.org/10.1137/0219069},
    xeprint = {https://doi.org/10.1137/0219069}
}

@article{BV97,
    author = {Bernstein, Ethan and Vazirani, Umesh},
    title = {Quantum complexity theory},
    year = {1997},
    volume = {26},
    journal = {SIAM Journal on  Computing},
pages = {1411--1473}
}

@INPROCEEDINGS{KW97,
  author={Kondacs, A. and Watrous, J.},
  booktitle={Proceedings 38th Annual Symposium on Foundations of Computer Science}, 
  title={On the power of quantum finite state automata}, 
  year={1997},
  volume={},
  number={},
  pages={66-75},
  doi={10.1109/SFCS.1997.646094}}

@book{KS60,
  title={Finite Markov Chains},
  author={Kemeny, J.G. and Snell, J.L.},
  xisbn={9780442043285},
  lccn={59015644},
  xseries={Finite Markov Chains},
  xurl={https://books.google.com.tr/books?id=WORLAAAAMAAJ},
  year={1960},
  publisher={Van Nostrand}
}

@article{DS92,
    author = {Dwork, Cynthia and Stockmeyer, Larry},
    title = {Finite State Verifiers {I}: The Power of Interaction},
    year = {1992},
    issue_date = {Oct. 1992},
    publisher = {Association for Computing Machinery},
    address = {New York, NY, USA},
    volume = {39},
    number = {4},
    xissn = {0004-5411},
    xurl = {https://doi.org/10.1145/146585.146599},
    xdoi = {10.1145/146585.146599},
    journal = {J. ACM},
    month = oct,
    pages = {800--828},
    numpages = {29}
}

@article{NO09,
title={Perfect computational equivalence between quantum \text{T}uring machines and finitely generated uniform quantum circuit families},
    author={Nishimura, Harumichi and Ozawa, Masanao},
    journal={Quantum Information Processing},
    volume = {8},
    pages = {13--24},
    year={2009}
}

@book{W00,
  author    = {Klaus Weihrauch},
  title     = {Computable Analysis: An Introduction},
  series    = {Texts in Theoretical Computer Science.
               An EATCS Series},
  publisher = {Springer},
  address   = {Berlin, Heidelberg},
  year      = {2000},
  doi       = {10.1007/978-3-642-56999-9}
}

@InProceedings{G90,
author="Geffert, Viliam",
editor="Paterson, Michael S.",
title="Nondeterministic computations in sublogarithmic space and space constructibility",
booktitle="Automata, Languages and Programming",
year="1990",
publisher="Springer Berlin Heidelberg",
address="Berlin, Heidelberg",
pages="111--124",
isbn="978-3-540-47159-2"
}

@article{GY18,
	author = {Gainutdinova, Aida and Yakaryılmaz, Abuzer},
	title = {Unary probabilistic and quantum automata on promise problems},
	xDOI= "10.1007/s11128-017-1799-0",
	xurl= "https://doi.org/10.1007/s11128-017-1799-0",
	journal = {Quantum Information Processing},
	year = 2018,
	volume = 17,
	number = 2,
	pages = "28",
}

@article{BGRY16,
author = {Bedn{\'a}rov{\'a}, Zuzana and Geffert, Viliam and Reinhardt, Klaus and Yakaryilmaz, Abuzer},
title = {New Results on the Minimum Amount of Useful Space},
journal = {International Journal of Foundations of Computer Science},
volume = {27},
number = {02},
pages = {259-281},
year = {2016},
doi = {10.1142/S0129054116400098},

URL = { 
    
        https://doi.org/10.1142/S0129054116400098
    
    

},
eprint = { 
    
        https://doi.org/10.1142/S0129054116400098
    
    

}
}

@InProceedings{KY21,
author="Khadieva, Aliya
and Yakary{\i}lmaz, Abuzer",
editor="Kostitsyna, Irina
and Orponen, Pekka",
title="Affine Automata Verifiers",
booktitle="Unconventional Computation and Natural Computation",
year="2021",
publisher="Springer International Publishing",
address="Cham",
pages="84--100",
isbn="978-3-030-87993-8"
}

\end{document}